\documentclass[aps,prl,twocolumn,superscriptaddress,amsmath,amssymb,floatfix,nobibnotes]{revtex4-2}
\usepackage{graphicx}
\usepackage{bm}
\usepackage{amsthm}
\usepackage[colorlinks=true,linkcolor=blue,citecolor=blue,urlcolor=blue]{hyperref}
\newtheorem{lemma}{Lemma}
\newtheorem{theorem}{Theorem}
\newtheorem{corollary}{Corollary}
\newtheorem{proposition}{Proposition}
\newcommand{\E}{\mathbb{E}}
\newcommand{\pq}{p_{\mathrm{Q}}}
\newcommand{\pc}{p_{\mathrm{C}}}

\begin{document}
\lefthyphenmin=2 \righthyphenmin=3

\title{Trained IQP Born machines are classically sampleable at their training precision}

\author{Jian Xu}
\email{jian.xu@riken.jp}
\affiliation{RIKEN Interdisciplinary Theoretical and Mathematical Sciences Program (iTHEMS), Wako, Saitama 351-0198, Japan}
\affiliation{RIKEN Center for Advanced Intelligence Project, Tokyo, Japan}
\author{Chao Li}
\affiliation{RIKEN Center for Advanced Intelligence Project, Tokyo, Japan}
\author{Delu Zeng}
\email[Corresponding author: ]{dlzeng@scut.edu.cn}
\affiliation{South China University of Technology, Guangzhou, China}
\author{Qibin Zhao}
\email[Corresponding author: ]{qibin.zhao@riken.jp}
\affiliation{RIKEN Center for Advanced Intelligence Project, Tokyo, Japan}

\date{\today}

\begin{abstract}
Classically trained, quantum deployed generative models built on instantaneous quantum polynomial (IQP) circuits now reach a thousand qubits, on the premise that quantum hardware is needed to sample from the trained circuit. For circuits with one- and two-body gates we give a closed-form classical sampler that reads only the trained parameters and needs neither data nor training. It matches every parity moment up to $4\sum_{i<j\in S}\theta_{ij}^2$, and for dense couplings of order $n^{-1/2}$, the regime trained models occupy, its kernel discrepancy decays as $n^{-2}$, with an exact prefactor for random couplings. Every marginal on $k$ qubits agrees with the circuit's in total variation up to $O(k^2/n)$, so every training objective that is Lipschitz in few-qubit marginals is reproduced, while a global parity can tell the two apart. On four public models with 484 to 1000 qubits it reaches MMD$^2$ between $10^{-7}$ and $4\times10^{-6}$.
\end{abstract}

\maketitle

\emph{Introduction.}
Sampling from IQP circuits is a canonical route to quantum computational advantage~\cite{HarrowMontanaro2017}: exact or multiplicative-error classical sampling would collapse the polynomial hierarchy~\cite{BremnerJozsaShepherd2011,ShepherdBremner2009}, and additive-error hardness follows under anticoncentration and average-case conjectures~\cite{BremnerMontanaroShepherd2016}, while a constant rate of noise makes them classically simulable~\cite{BremnerMontanaroShepherd2017}. This makes IQP circuits natural candidates for quantum generative models~\cite{LiuWang2018,Coyle2020}. A key obstacle is training, because likelihoods of hard distributions are not classically computable. The ``train classically, deploy quantumly'' paradigm~\cite{RecioArmengol2025,IQPopt2025} removes the obstacle. Parity moments $\langle Z_S\rangle$ of IQP circuits admit efficient unbiased classical estimators~\cite{VandenNest2011}, the maximum mean discrepancy (MMD)~\cite{Gretton2012} with a Gaussian kernel is a weighted sum of squared moment differences, and so the circuit can be trained against data on a classical computer and only then sampled on hardware. Models with up to 1000 qubits have been trained this way and their parameters released~\cite{RecioArmengol2025}.

Whether the deployment step needs quantum hardware has become the central question~\cite{Crognaletti2026,Kurkin2026,Raj2026,Ryu2026}. Crognaletti \emph{et al.}~\cite{Crognaletti2026} fit mixtures of $10^4$ product distributions to $10^6$ exactly computed moments and spoof the trained MNIST and genomic circuits in MMD. Kurkin \emph{et al.}~\cite{Kurkin2026} identify a near-uniform regime in which moment spoofing from the circuit description is provably efficient, and leave open whether such a sampler can be built for every IQP Born machine. Ryu \emph{et al.}~\cite{Ryu2026} replace random subsets of qubits by classical random bits to fit large circuits on small hardware. Trainability from data-dependent small-angle initializations has been analysed~\cite{Lerch2026}, and hidden qubits with kernel-adaptive training make the model class universal~\cite{Kurkin2025}.

Here we show that the trained circuits themselves already contain an explicit classical sampler. Each qubit is sampled independently given random classical signs for its partners, with no fitting step. We prove that the sampler reproduces every parity moment up to the squared couplings \emph{inside} the measured subset, which turns into an $O(n^{-2})$ bound on the kernel discrepancy for dense, weak couplings. This is precisely the regime in which the public models lie: their pair couplings have root-mean-square $c/\sqrt n$ with $c\approx0.3$ to $0.8$. Numerically, the training-free sampler matches the four public models of Ref.~\cite{RecioArmengol2025} to MMD$^2\approx10^{-7}$ to $4\times10^{-6}$, three to four orders of magnitude below the discrepancy of the circuits themselves to held-out data where those data are available.

\emph{Setting.}
An IQP Born machine with one- and two-body gates prepares $|\psi_\theta\rangle=H^{\otimes n}e^{-if_\theta(Z)}H^{\otimes n}|0^n\rangle$, with $f_\theta(Z)=\sum_i\theta_iZ_i+\sum_{i<j}\theta_{ij}Z_iZ_j$, and outputs $x\in\{0,1\}^n$ with probability $\pq(x)=|\langle x|\psi_\theta\rangle|^2$. We write $\theta_{ij}=\theta_{ji}$, $\theta_{ii}=0$, and denote parity moments by $\mu(S)=\E_x(-1)^{\sum_{i\in S}x_i}$. For bit strings the Gaussian-kernel MMD used in training is~\cite{RecioArmengol2025,Crognaletti2026}
\begin{equation}
\mathrm{MMD}^2_\sigma(p,q)=\E_{S\sim\mathrm{Bern}(a)^{n}}\big[\mu_p(S)-\mu_q(S)\big]^2,
\label{eq:mmd}
\end{equation}
with $a=(1-e^{-1/2\sigma^2})/2$, so a subset is weighted by its size: the kernel sees subsets of typical size $m=an$, and the bandwidth heuristics used in practice keep $m$ of order one to ten. This is the high-dimensional regime in which Gaussian-kernel discrepancies are known to respond mainly to low-order moment differences~\cite{Ramdas2015,YanZhang2023}.

\emph{Exact moments.}
Conjugating $Z_S$ by $H^{\otimes n}$ gives $X_S$, which anticommutes with $Z_i$ for $i\in S$ and with $Z_iZ_j$ when exactly one of $i,j$ lies in $S$. Moving $X_S$ through $e^{-if_\theta}$ and averaging the partners $j\notin S$ (details in the Supplemental Material) yields the following identity.
\begin{lemma}\label{lem:exact}
For every $S$ with $|S|=k$,
\begin{align}
\mu_{\mathrm Q}(S)&=\E_{z\in\{\pm1\}^S}\big[A_S(z)\big],\label{eq:exact}\\
A_S(z)&=\cos\!\Big(2\!\sum_{i\in S}\theta_iz_i\Big)\prod_{j\notin S}\cos\!\Big(2\!\sum_{i\in S}\theta_{ij}z_i\Big).\nonumber
\end{align}
\end{lemma}
It evaluates any $k$-th order moment exactly in time $O(2^kkn)$; we verified it against full state vectors to $10^{-16}$. Equivalent closed forms are known for correlation functions of Ising dynamics from product states~\cite{FossFeig2013}; Eq.~\eqref{eq:exact} is their IQP form with single-qubit fields.

\emph{Mean-field sampler.}
Equation~\eqref{eq:exact} suggests reading each factor $\cos(2\sum_i\theta_{ij}z_i)$ as the effect of partner $j$ on the qubits in $S$. The following sampler does this for every qubit at once. Draw $z\in\{\pm1\}^n$ uniformly, set $h_i(z)=\theta_i+\sum_{j}\theta_{ij}z_j$, and draw the bits independently with
\begin{equation}
\Pr(x_i=1\mid z)=\sin^2 h_i(z).
\label{eq:sampler}
\end{equation}
This is the output of the product of single-qubit rotations $e^{-ih_iX_i}$ on $|0\rangle$, so a sample costs $O(n^2)$ operations. Each qubit acts on the others only through a random classical sign, which is how a fully dephased qubit acts through a $ZZ$ gate~\cite{Ryu2026}. Unlike a partition into quantum and classical qubits, however, every qubit is simultaneously sampled and used as a classical control, so the sampler keeps all couplings. Replacing partners by random classical spins also underlies discrete truncated Wigner methods for spin dynamics~\cite{Schachenmayer2015PRX,Schachenmayer2015NJP,Sundar2019}; here the resulting error is bounded rigorously (Theorem~\ref{thm:moment}). By the same computation as for Lemma~\ref{lem:exact},
\begin{align}
\mu_{\mathrm C}(S)&=\E_{z\in\{\pm1\}^S}\big[A_S(z)\,I_S(z)\big],\label{eq:mf}\\
I_S(z)&=\prod_{j\in S}\cos\!\Big(2\!\!\sum_{i\in S\setminus j}\!\theta_{ij}z_i\Big).\nonumber
\end{align}
The only difference from the circuit is the factor $I_S$, which collects the couplings internal to $S$. In particular all single-bit marginals agree exactly, and $\mu_{\mathrm C}(S)=\mu_{\mathrm Q}(S)$ whenever $S$ contains no coupled pair.

\emph{Moment bound.}
\begin{theorem}\label{thm:moment}
For every $\theta$ and every $S$,
$\big|\mu_{\mathrm Q}(S)-\mu_{\mathrm C}(S)\big|\le4\sum_{i<j\in S}\theta_{ij}^2 .$
\end{theorem}
\begin{proof}
By Eqs.~\eqref{eq:exact} and \eqref{eq:mf} the difference is $\E_z[A_S(1-I_S)]$ with $|A_S|\le1$. For numbers $c_j\in[-1,1]$, $0\le1-\prod_jc_j\le\sum_j(1-c_j)$, and $1-\cos2u\le2u^2$. With $u_j=\sum_{i\in S\setminus j}\theta_{ij}z_i$ and $\E_zu_j^2=\sum_{i\in S\setminus j}\theta_{ij}^2$, summing over $j\in S$ gives the claim.
\end{proof}
For a pair the difference is exact: $I_{\{i,j\}}=\cos^2(2\theta_{ij})$ does not depend on $z$, so $\mu_{\mathrm Q}(\{i,j\})-\mu_{\mathrm C}(\{i,j\})=\mu_{\mathrm Q}(\{i,j\})\sin^2(2\theta_{ij})$. The sampler misses exactly the part of each pair correlation that the coupling between the two qubits creates.
Averaging the square of the bound over the kernel distribution in Eq.~\eqref{eq:mmd} gives a discrepancy bound in terms of three coupling statistics: $F=\sum_{i<j}\theta_{ij}^2$, the row norms $r_i^2=\sum_j\theta_{ij}^2$, and $\sum_{i<j}\theta_{ij}^4$.
\begin{corollary}\label{cor:mmd}
$\mathrm{MMD}^2_\sigma(\pq,\pc)\le16\big[a^4F^2+a^3\sum_ir_i^4+a^2\sum_{i<j}\theta_{ij}^4\big]$.
For dense couplings with $F=c^2n/2$, $r_i\le\rho$ and $|\theta_{ij}|\le\kappa/\sqrt n$, at kernel size $a=m/n$,
\begin{equation}
\mathrm{MMD}^2_\sigma(\pq,\pc)\le\frac{16}{n^2}\Big[\frac{m^4c^4}{4}+m^3\rho^4+\frac{m^2c^2\kappa^2}{2}\Big].
\label{eq:cor}
\end{equation}
For any couplings, $\mathrm{MMD}^2_\sigma(\pq,\pc)\le8a^2F$, and $\mathrm{MMD}^2_\sigma(\pq,\pc)\le4a^2L$ if $L$ pairs are coupled.
\end{corollary}
Keeping only the pairs in Eq.~\eqref{eq:mmd}, every other term being nonnegative, gives a matching lower bound.
\begin{corollary}\label{cor:lower}
For every $\theta$, $\mathrm{MMD}^2_\sigma(\pq,\pc)\ge a^2(1-a)^{n-2}\sum_{i<j}\mu_{\mathrm Q}(\{i,j\})^2\sin^4(2\theta_{ij})$.
\end{corollary}
If $|\theta_{ij}|\le\pi/4$, then $\sin^4(2\theta_{ij})\ge(4/\pi)^4\theta_{ij}^4$, so for couplings of order $n^{-1/2}$, pair correlations of order one and $a=m/n$ the lower bound is of order $m^2e^{-m}n^{-2}$. The rate $n^{-2}$ of Corollary~\ref{cor:mmd} is therefore tight.
The bounds of Corollary~\ref{cor:mmd} hold for all parameters, including the single-qubit angles, which can be large; its last two hold however strong the couplings are. When partners act weakly on $S$, the decay of high-order moments sharpens the moment bound.
\begin{theorem}\label{thm:decay}
Let $w_j=(\theta_{ij})_{i\in S}$ and $M_S=\sum_{j\notin S}w_jw_j^{\top}$. If $\sum_{i\in S}|\theta_{ij}|\le\pi/4$ for all $j\notin S$, then $|\mu_{\mathrm Q}(S)|\le e^{-2|S|\lambda_{\min}(M_S)}$ and $|\mu_{\mathrm Q}(S)-\mu_{\mathrm C}(S)|\le4e^{-2|S|\lambda_{\min}(M_S)}\sum_{i<j\in S}\theta_{ij}^2$.
\end{theorem}
The proof uses $\cos x\le e^{-x^2/2}$ for $|x|\le\pi/2$ and $z^{\top}M_Sz\ge|S|\lambda_{\min}(M_S)$. For dense random couplings $\lambda_{\min}(M_S)\approx c^2$, so the error of a $k$-th order moment is suppressed by $e^{-2c^2k}$ on top of the $k^2/n$ prefactor.

\emph{Local marginals.}
The moment bound extends from single moments to whole marginal distributions. Let $p^A$ denote the marginal on a set $A$ of qubits and $F_A=\sum_{i<j\in A}\theta_{ij}^2$.
\begin{theorem}\label{thm:local}
For every $\theta$ and every $A$, $\mathrm{TV}(\pq^A,\pc^A)\le c_0F_A$ with $c_0=\tfrac{1+\sqrt{15}}{2}+1+\sqrt3<5.17$.
\end{theorem}
Tracing out the other qubits leaves on $A$ a mixture, over their random signs, of circuits with local fields and the same internal couplings. Given these signs, the circuit and the sampler are both perturbations of one product distribution that are even in the sign of the perturbation, so their first-order terms cancel and each lies within a multiple of $F_A$ of it (Supplemental Material). The bound does not grow with $|A|$ and holds for any single-qubit angles and any couplings leaving $A$. For an isolated pair without fields $\mathrm{TV}=\sin^2(2\theta_{ij})/2\approx2\theta_{ij}^2$, so the dependence on $F_A$ is optimal. With $|\theta_{ij}|\le\kappa/\sqrt n$, every marginal on $k$ qubits lies within $c_0\kappa^2k(k-1)/(2n)$ of the circuit's. One explicit sampler is thus correct on all local marginals at once, whereas general samplers for $k$-qubit marginals of circuits with a single diagonal layer carry an error growing as $2^k$~\cite{Zhang2025}.

\emph{Learning objectives.}
Theorems~\ref{thm:moment} and~\ref{thm:local} extend to any objective built from few-qubit statistics.
\begin{corollary}\label{cor:loss}
Let $\mathcal L(p)=\E_{A\sim\pi}\,\ell_A(p^A)$ with $|\ell_A(p)-\ell_A(q)|\le L\,\mathrm{TV}(p,q)$ for every $A$. Then $|\mathcal L(\pq)-\mathcal L(\pc)|\le c_0L\,\E_{A\sim\pi}F_A$. For weights $w_S\ge0$ with $\sum_Sw_S=1$, $\sum_Sw_S[\mu_{\mathrm Q}(S)-\mu_{\mathrm C}(S)]^2\le16\,\E_{S\sim w}F_S^2$.
\end{corollary}
The losses $\ell_A$ may depend on data and include distances between local marginals and discriminators that read a few qubits; $w=\mathrm{Bern}(a)^n$ gives Corollary~\ref{cor:mmd}. For $|\theta_{ij}|\le\kappa/\sqrt n$ the first bound vanishes whenever $\E|A|^2=o(n)$. An objective that reads all qubits can separate the models: for $n/2$ disjoint pairs with $\theta_{2i-1,2i}=c/\sqrt n$ and no fields, $\mu_{\mathrm Q}([n])=1$ while $\mu_{\mathrm C}([n])\to e^{-2c^2}$, although every $k$-qubit marginal agrees to $O(k/n)$ (Supplemental Material).

For random couplings the average discrepancy can be computed exactly.
\begin{proposition}\label{prop:ens}
Let $\theta_i$ be independent and uniform on $[-\pi,\pi]$, let $\theta_{ij}$ ($i<j$) be independent $\mathcal N(0,c^2/n)$, and let $a=m/n$. With $x=\tfrac m2e^{-4c^2}$,
\begin{equation}
\lim_{n\to\infty}n^2\,\E_\theta\,\mathrm{MMD}^2_\sigma(\pq,\pc)=4c^4e^{x-m}\big(x^4+6x^3+6x^2\big).
\label{eq:ens}
\end{equation}
\end{proposition}
Three factors combine (Supplemental Material). Averaging the single-qubit angles removes all cross terms in $(\mu_{\mathrm Q}-\mu_{\mathrm C})^2$ except $z'=\pm z$, a factor $2^{-k}$; the partners outside $S$ give $e^{-4c^2k}$; and the internal couplings give $4c^4k^2(k^2-1)/n^2$. Summing over $k\sim\mathrm{Poisson}(m)$ gives Eq.~\eqref{eq:ens}. On average the two distributions thus differ only at orders whose weight decays as $(e^{-4c^2}/2)^k$. The Supplemental Material also gives the exact finite-$n$ average.

\begin{figure}[t]
\includegraphics[width=\columnwidth]{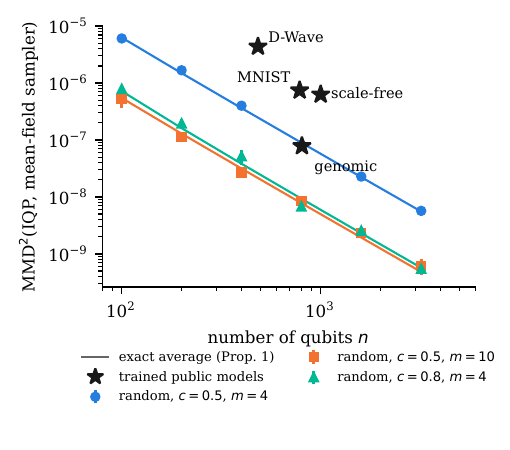}
\caption{Kernel discrepancy between IQP circuits and the mean-field sampler. Markers: random dense couplings $\theta_{ij}\sim\mathcal N(0,c^2/n)$ with uniform single-qubit angles, kernel size $m=an$ (mean of 3 instances $\times$ 800 kernel-sampled subsets; error bars are standard errors over instances). Lines: exact ensemble average at each $n$ (Proposition~\ref{prop:ens} and Supplemental Material). Stars: the four trained public models of Ref.~\cite{RecioArmengol2025}, averaged over their training bandwidths.}
\label{fig:scaling}
\end{figure}

\emph{Scaling.}
Figure~\ref{fig:scaling} compares simulated discrepancies on random dense couplings with the exact ensemble average. Over 1.5 decades in $n$ the data follow the exact curves within 2.5 standard errors and approach the limits $n^2\,\E\,\mathrm{MMD}^2=0.057$, $0.0049$ and $0.0058$ of Eq.~\eqref{eq:ens}. Stronger couplings and larger kernel subsets give \emph{smaller} discrepancies, because they suppress the high-order moments on which the two distributions differ.

\emph{Public trained models.}
We applied the sampler to the released parameters of the four two-body models of Ref.~\cite{RecioArmengol2025}: D-Wave (484 qubits), MNIST (784), genomic (805) and scale-free (1000). Their pair couplings are dense with $c=\sqrt n\,\mathrm{rms}(\theta_{ij})=0.77,0.33,0.52,0.57$. Averaged over the training bandwidths and estimated from 3000 kernel-sampled subsets per bandwidth (Supplemental Material), the discrepancies are
$\mathrm{MMD}^2(\pq,\pc)=4.4\times10^{-6}$, $7.4\times10^{-7}$, $7.8\times10^{-8}$ and $6.3\times10^{-7}$, respectively. For comparison, the product of the circuit's exact marginals gives $1.4\times10^{-2}$, $1.4\times10^{-3}$, $2.6\times10^{-3}$ and $1.9\times10^{-2}$; the trained genomic and D-Wave circuits are themselves at $7.7\times10^{-4}$ and $7.2\times10^{-3}$ from held-out data with the same bandwidths, as reported in Ref.~\cite{RecioArmengol2025} (we reproduce the genomic value). The exact pair bound of Corollary~\ref{cor:lower} accounts for $45\%$ (genomic), $47\%$ (D-Wave), $8\%$ (MNIST) and $10\%$ (scale-free) of these values: the trained pair correlations are of order one (root mean square 0.19 to 0.66), and for the first two models about half of the discrepancy is pairwise. The classical sampler is therefore $10^{3}$ to $10^4$ times closer to the circuit than the circuit is to the data it was trained on. Because the bandwidth-averaged kernel defines a metric, $|\mathrm{MMD}(\pc,p_{\mathrm{data}})-\mathrm{MMD}(\pq,p_{\mathrm{data}})|\le\mathrm{MMD}(\pq,\pc)$: replacing the circuit by the sampler changes the model's distance to held-out data by at most $1.0\%$ (genomic) and $2.5\%$ (D-Wave). Local marginals agree as well: over 64 random six-qubit sets the total variation averages $8.6\times10^{-4}$ (genomic), $5.5\times10^{-3}$ (D-Wave), $7.1\times10^{-4}$ (MNIST) and $1.3\times10^{-3}$ (scale-free), with Theorem~\ref{thm:local} giving $0.024$, $0.096$, $0.011$ and $0.026$. The agreement carries over to prediction. Imputing each interior SNP of the genomic model from two neighbors on each side, the circuit and the sampler decide differently in 7 of the 12816 combinations of site and context, so on any population their accuracies differ by at most $0.87$ percentage points and their conditional log losses by at most $0.0043$ bits per site. On 280 individuals outside the training set of Ref.~\cite{RecioArmengol2025} both reach $70.4\%$ accuracy, against $65.7\%$ for single-site frequencies and $71.6\%$ for local frequencies counted in the training data (Supplemental Material). At the precision at which the circuit was trained and evaluated, the sampler is the same model.

\begin{figure}[t]
\includegraphics[width=\columnwidth]{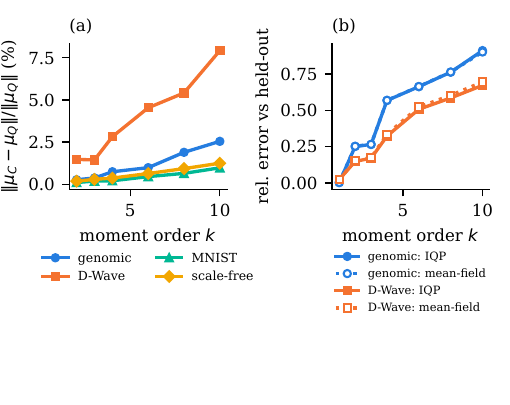}
\caption{(a) Relative deviation of the mean-field moments from the exact circuit moments, by order, on 300 random subsets per order. (b) Bias-corrected relative error of circuit (filled) and sampler (open) moments with respect to held-out data, contiguous SNP blocks (genomic) and random subsets (D-Wave).}
\label{fig:orders}
\end{figure}

Figure~\ref{fig:orders}(a) resolves the agreement by order. Up to tenth order the mean-field moments deviate from the circuit by at most 1.3\% (MNIST, scale-free), 2.5\% (genomic) and 8\% (D-Wave, the most strongly coupled model). The deviation grows with the order, as expected from the growing number of internal pairs in Theorem~\ref{thm:moment}. Figure~\ref{fig:orders}(b) shows the consequence for the learning task: measured against held-out data, the circuit and the sampler make the same errors at every order. Whatever the circuit learned about the data at the orders the kernel can see, the sampler reproduces.

\begin{figure}[t]
\includegraphics[width=\columnwidth]{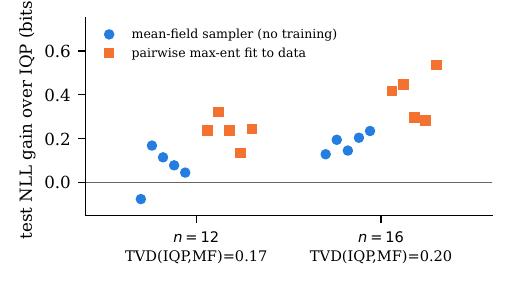}
\caption{Exact comparison at small $n$: two-body IQP circuits trained on 12- and 16-SNP windows of the genomic data, with train and test split by individual. Test negative log-likelihood gain over the trained circuit, for the mean-field sampler built from its parameters (circles) and a pairwise maximum-entropy model fitted directly to the data (squares). Five windows each.}
\label{fig:smalln}
\end{figure}

\emph{Beyond the kernel.}
At small $n$ we can compare full distributions. We trained two-body IQP circuits on 12- and 16-SNP windows of the genomic data~\cite{RecioArmengol2025} with the MMD objective, splitting train and test by individual rather than by haplotype. In total variation the two distributions differ, $\mathrm{TVD}(\pq,\pc)=0.17$ and $0.20$, and their Kullback--Leibler divergence $D(\pq\|\pc)$, $0.17$ and $0.21$ bits, grows in proportion to $n$, by about $0.013$ bits per qubit from $n=8$ to $20$ (Supplemental Material). The difference is spread over the whole string: by Theorem~\ref{thm:local} every marginal on a few qubits stays close, while the divergence of the full distribution accumulates qubit by qubit. Their kernel discrepancy, $3.5\times10^{-4}$ and $2.3\times10^{-4}$, is a third to a sixth of the circuits' discrepancy to test data; extrapolated as $n^{-2}$ from $n=16$ to $n=805$ it predicts $9\times10^{-8}$, close to the $7.8\times10^{-8}$ measured on the public genomic model. In held-out likelihood the sampler is the better generative model (Fig.~\ref{fig:smalln}): its test log-likelihood exceeds the circuit's by $0.07\pm0.04$ bits ($n=12$, 4 of 5 windows) and $0.18\pm0.02$ bits ($n=16$, 5 of 5). The part of the circuit distribution that the sampler misses is thus not structure learned from the data; given only low-order statistics, the maximum-entropy completion is the one that minimizes the worst-case log loss~\cite{GrunwaldDawid2004}. A plain pairwise maximum-entropy model fitted to the data does better than both, by $0.24$ and $0.40$ bits. It also has the lower test total variation in all 20 windows from $n=8$ to $20$, and the lower test kernel discrepancy at the circuit's own training bandwidths in 18 of them: the trained circuit loses to the classical model on its own objective. Objectives that see higher orders do not reverse this: on the same exact objective, down to bandwidths that weight all orders equally, a pairwise Ising model with as many parameters beats the circuit in training objective in all 40 cases at $n=12$ and 16, and in test likelihood in 38 of them, and adding the circuit's higher-order part to its pairwise maximum-entropy projection lowers the test likelihood in all 15 windows (Supplemental Material).

\emph{Discussion.}
The classical training stage of IQP Born machines can only certify what the kernel sees, and for dense weak couplings everything the kernel sees, and every marginal on a few qubits, is reproduced by an explicit sampler built from the trained parameters. This answers the question of Ref.~\cite{Kurkin2026} in the regime where trained models actually sit, which is far from near-uniform: the models' outputs are strongly concentrated and their low-order moments are large. It also explains why the trained spoofers of Ref.~\cite{Crognaletti2026} succeed, and removes their fitting step. Re-implemented, a spoofer needs $3\times10^{6}$ exact moments and six minutes on a GPU to fit $8\times10^{6}$ parameters to a comparable discrepancy; the sampler is ready at once (Supplemental Material).

For local objectives the bounds point to what a circuit must do to escape: carry couplings of order one \emph{inside} the subsets the kernel weights. Because these subsets are random, sparse couplings do not help: with $L=O(n)$ coupled pairs, Corollary~\ref{cor:mmd} gives $\mathrm{MMD}^2\le4m^2L/n^2=O(n^{-1})$ however strong the couplings. A discrepancy that does not vanish with $n$ requires $F=\Omega(n^2/m^2)$, that is, couplings of order $1/m$ on a finite fraction of all pairs. With $m$ of order one to ten these are dense couplings of order one, far from the $n^{-1/2}$ scale of the trained models. Hidden qubits~\cite{Kurkin2025} do not provide such couplings by themselves: visible moments are moments of the full circuit on subsets of visible qubits, so the sampler and its bounds apply unchanged. Whether circuits with dense order-one couplings, or kernels that adaptively reweight the orders they see~\cite{Kurkin2025}, can be trained classically to useful accuracy, and whether their kernel-visible moments then remain classically hard to reproduce, is open. In the meantime the mean-field sampler gives a baseline that costs nothing to compute, and any claim of deployment advantage for a trained two-body IQP model should be measured against it. Lemma~\ref{lem:exact} extends to gates of higher weight, where a gate contributes when its overlap with $S$ is odd.

\begin{acknowledgments}
We acknowledge support from RIKEN Quantum (\url{https://rq.riken.jp/}). Large language models (Claude, Anthropic; Codex, OpenAI) were used to assist with deriving and checking analytical results, writing code, running analyses and drafting text. The authors reviewed and edited all such content and take full responsibility for the paper.
\end{acknowledgments}

\clearpage
\onecolumngrid
\begin{center}\textbf{Supplemental Material}\end{center}

\emph{S1. Proof of Lemma~\ref{lem:exact} and Eq.~\eqref{eq:mf}.}
Write $|+\rangle=H^{\otimes n}|0^n\rangle$ and $U=e^{-if_\theta(Z)}$. Then $\mu_{\mathrm Q}(S)=\langle+|U^\dagger X_SU|+\rangle$. Since $X_S$ flips the sign of $Z_i$ for $i\in S$, $X_SU=U'X_S$ where $U'$ has $f_\theta$ with $Z_i\to-Z_i$ for $i\in S$. Terms with zero or two indices in $S$ are unchanged, so $U^\dagger U'=\exp\{2i[\sum_{i\in S}\theta_iZ_i+\sum_{i\in S,j\notin S}\theta_{ij}Z_iZ_j]\}$, a diagonal operator. As $X_S|+\rangle=|+\rangle$ and $|+\rangle$ is the uniform superposition, $\mu_{\mathrm Q}(S)=\E_{z\in\{\pm1\}^n}\exp\{2i[\sum_{i\in S}\theta_iz_i+\sum_{i\in S,j\notin S}\theta_{ij}z_iz_j]\}$. The variables $z_j$, $j\notin S$, appear linearly in the exponent and are independent, so averaging them gives $\prod_{j\notin S}\cos(2\sum_{i\in S}\theta_{ij}z_i)$. The remaining average over $z_S$ is real because the product of cosines is even in $z_S$, which turns $e^{2i\sum\theta_iz_i}$ into the cosine of Eq.~\eqref{eq:exact}.

For the sampler, $\E[(-1)^{x_i}\mid z]=1-2\sin^2h_i=\cos2h_i$, so $\mu_{\mathrm C}(S)=\E_z\prod_{i\in S}\cos2h_i(z)$. Write each cosine as $\E_{w_i}e^{2iw_ih_i}$ with an independent sign $w_i$. The exponent is $2\sum_{i\in S}w_i(\theta_i+\sum_{j\notin S}\theta_{ij}z_j)+2\sum_{i\ne j\in S}w_i\theta_{ij}z_j$. The first part has the same law as in the circuit with $z_S$ renamed $w_S$; averaging $z_j$ for $j\notin S$ gives $A_S(w)$. The second part involves $z_j$, $j\in S$, which now appear linearly and independently of $A_S$; averaging them gives $\prod_{j\in S}\cos(2\sum_{i\in S\setminus j}\theta_{ij}w_i)=I_S(w)$.

\emph{S2. Proof of Corollary~\ref{cor:mmd}.}
Let $Y_S=\sum_{i<j\in S}\theta_{ij}^2$ for $S\sim\mathrm{Bern}(a)^n$. Expanding $Y_S^2$ over pairs of edges $e,f$, the probability that both lie in $S$ is $a^{|e\cup f|}$: $a^2$ for $e=f$, $a^3$ for edges sharing one vertex, $a^4$ for disjoint edges. The three sums are bounded by $\sum\theta_{ij}^4$, $\sum_ir_i^4$ and $F^2$. Theorem~\ref{thm:moment} and Eq.~\eqref{eq:mmd} give the claim; Eq.~\eqref{eq:cor} follows by substitution, using $\sum_{i<j}\theta_{ij}^4\le\max\theta_{ij}^2\,F$. For the last two bounds let $\Delta_S=\mu_{\mathrm Q}(S)-\mu_{\mathrm C}(S)$. Since $|\Delta_S|\le2$, Theorem~\ref{thm:moment} gives $\Delta_S^2\le2|\Delta_S|\le8Y_S$, and $\E Y_S=a^2F$. Moreover $\Delta_S=0$ unless $S$ contains a coupled pair, which happens with probability at most $a^2L$, so $\E\Delta_S^2\le4a^2L$.

\emph{S3. Proof of Theorem~\ref{thm:decay}.}
Under the condition, $|2w_j\cdot z|\le2\sum_{i\in S}|\theta_{ij}|\le\pi/2$ for each $j\notin S$, and $0\le\cos(2w_j\cdot z)\le e^{-2(w_j\cdot z)^2}$. Hence $|A_S(z)|\le\exp(-2z^{\top}M_Sz)\le e^{-2|S|\lambda_{\min}(M_S)}$ since $z^{\top}z=|S|$. Then $|\mu_{\mathrm Q}|\le\E|A_S|$ and $|\mu_{\mathrm Q}-\mu_{\mathrm C}|\le\E[|A_S|(1-I_S)]$, and the second factor is bounded as in Theorem~\ref{thm:moment}.

\emph{S4. Proof of Theorem~\ref{thm:local}.}
Let $k=|A|$ and let $z$ collect signs for the qubits outside $A$. The final Hadamards on those qubits do not affect the marginal on $A$, and the states $|z\rangle$ are orthogonal, so before its own Hadamards $A$ is in the uniform mixture over $z$ of $2^{-k/2}\sum_{r\in\{\pm1\}^A}e^{-i[h\cdot r+g(r)]}|r\rangle$, with fields $h_i=\theta_i+\sum_{j\notin A}\theta_{ij}z_j$ and $g(r)=\sum_{i<j\in A}\theta_{ij}r_ir_j$. Given $z$, the sampler draws signs $s\in\{\pm1\}^A$ for the internal partners and outputs the product distribution with fields $h+Js$, $J=(\theta_{ij})_{i,j\in A}$. By convexity of the total variation it suffices to compare both sides, at fixed $z$, with the product distribution $P_0$ with fields $h$.

For a real function $g$ on $\{\pm1\}^A$, let $u_t$ be the amplitude vector after the Hadamards of $2^{-k/2}\sum_re^{-i[h\cdot r+t\,g(r)]}|r\rangle$ and $P_t=|u_t|^2$. With $\E$ the uniform average over $r$, $\|\partial_tu_t\|_2^2=\E g^2$ and $\|\partial_t^2u_t\|_2^2=\E g^4$, so $\|\partial_t^2P_t\|_1\le2\|\partial_tu_t\|_2^2+2\|u_t\|_2\|\partial_t^2u_t\|_2=2(\E g^2+\sqrt{\E g^4})$. Taylor's formula with integral remainder at $t=\pm1$ then gives $\mathrm{TV}\big(\tfrac12(P_1+P_{-1}),P_0\big)\le\tfrac12(\E g^2+\sqrt{\E g^4})$.

Circuit: take $g$ the internal quadratic form. The substitution $r\to-r$ flips $h\cdot r$ and leaves $g$ invariant, so $u_{-1}(x)=(-1)^{|x|}\overline{u_1(x)}$ and $P_{-1}=P_1$, the circuit marginal given $z$. Here $\E g^2=F_A$. Taking absolute values of the coefficients and replacing the signs by standard Gaussians does not decrease $\E g^4$; the Gaussian form equals $\sum_l\lambda_l(G_l^2-1)$, where $\lambda_l$ are the eigenvalues of the matrix with zero diagonal and entries $|\theta_{ij}|/2$ and $2\sum_l\lambda_l^2=F_A$, so $\E g^4\le3F_A^2+48\sum_l\lambda_l^4\le15F_A^2$. The circuit is therefore within $\tfrac{1+\sqrt{15}}2F_A$ of $P_0$.

Sampler: pair $s$ with $-s$ and take $g(r)=v\cdot r$, $v=Js$. Then $P_{\pm1}$ are the product distributions with fields $h\pm v$, $\E g^2=\|v\|^2$ and $\E g^4\le3\|v\|^4$, so the pair average is within $\tfrac{1+\sqrt3}2\|v\|^2$ of $P_0$. Since $\E_s\|v\|^2=\sum_{i,j\in A}\theta_{ij}^2=2F_A$, the sampler is within $(1+\sqrt3)F_A$ of $P_0$. The triangle inequality and the average over $z$ give the theorem. For an isolated pair without fields only the moment of $\{i,j\}$ differs, by $\sin^2(2\theta_{ij})$, which gives $\mathrm{TV}=\sin^2(2\theta_{ij})/2$. Numerically, over random and adversarially optimized instances with up to four qubits in $A$, the ratio $\mathrm{TV}/F_A$ never exceeds this value of $2$.

\emph{S5. Proof of Corollary~\ref{cor:loss} and the global-parity example.}
For each $A$, $|\ell_A(\pq^A)-\ell_A(\pc^A)|\le L\,\mathrm{TV}(\pq^A,\pc^A)\le c_0LF_A$ by Theorem~\ref{thm:local}; averaging over $\pi$ gives the first bound, and $F_A\le\kappa^2|A|(|A|-1)/(2n)$ turns it into $c_0L\kappa^2\,\E|A|(|A|-1)/(2n)$, which vanishes whenever $\E|A|^2=o(n)$. Squaring Theorem~\ref{thm:moment}, $[\mu_{\mathrm Q}(S)-\mu_{\mathrm C}(S)]^2\le16F_S^2$ for every $S$, and averaging over $w$ gives the second. Examples with $L=1$ are $\ell_A(p)=\mathrm{TV}(p,p_{\mathrm{data}}^A)$, by the triangle inequality, and $\ell_A(p)=\E_pf_A$ for any $f_A:\{0,1\}^A\to[0,1]$, which includes a discriminator reading the qubits in $A$. The cross entropy $\ell_A(p)=-\sum_xp_{\mathrm{data}}^A(x)\log p(x)$ has $L=2/\delta$ on marginals bounded below by $\delta$, since $|\log p-\log q|\le|p-q|/\delta$.

For the pair circuit, $S=[n]$ has no partners outside it and no fields, so $A_S=1$ in Lemma~\ref{lem:exact} and $\mu_{\mathrm Q}([n])=1$: the circuit outputs only strings of even weight. In Eq.~\eqref{eq:mf} each qubit sees only its partner, so $I_{[n]}(z)=\cos^n(2c/\sqrt n)$ for every $z$. The sampler puts probability $(1-\mu_{\mathrm C}([n]))/2$ on odd strings, which the circuit never outputs, so $\mathrm{TV}(\pq,\pc)\ge(1-\mu_{\mathrm C}([n]))/2\to(1-e^{-2c^2})/2$. A set of $k$ qubits contains at most $k/2$ coupled pairs, so $F_A\le c^2k/(2n)$ and Theorem~\ref{thm:local} gives $\mathrm{TV}(\pq^A,\pc^A)\le c_0c^2k/(2n)$. Theorem~\ref{thm:moment} gives $|\mu_{\mathrm Q}([n])-\mu_{\mathrm C}([n])|\le2c^2$, against the exact limit $1-e^{-2c^2}$, so it is tight to leading order in $c$. State vectors at $n=8$ and 10 reproduce $\mu_{\mathrm Q}([n])=1$ and $\mu_{\mathrm C}([n])=\cos^n(2c/\sqrt n)$ to $10^{-6}$.

\emph{S6. Proof of Proposition~\ref{prop:ens} and the finite-$n$ average.}
Fix $S$ with $|S|=k$ and write $\Delta_S=\E_z[A_S(z)(1-I_S(z))]$. Then $\Delta_S^2=\E_{z,z'}[A_S(z)A_S(z')(1-I_S(z))(1-I_S(z'))]$. The single-qubit angles enter only through $\cos(2\theta_S\cdot z)\cos(2\theta_S\cdot z')$, whose average over uniform $\theta_i$ is $\tfrac12(\mathbf 1_{z=z'}+\mathbf 1_{z=-z'})$, since $\E\cos4\theta_i=0$. All other factors are even in $z$, so $\E_\theta\Delta_S^2=2^{-k}\E_z\E_\theta[\prod_{j\notin S}\cos^2(2w_j\cdot z)\,(1-I_S(z))^2]$. The couplings crossing the boundary of $S$ and those inside $S$ are independent. With $v=c^2/n$, $w_j\cdot z\sim\mathcal N(0,kv)$ gives $\E\cos^2(2w_j\cdot z)=(1+e^{-8kv})/2$. Inside $S$, replacing $\theta_{ij}$ by $\theta_{ij}z_iz_j$ leaves the law unchanged, so $I_S(z)$ has the law of $I=\prod_{j\in S}\cos(2U_j)$ with $U_j=\sum_{i\in S\setminus j}\theta_{ij}$. Hence
\begin{equation*}
\E_\theta\Delta_S^2=2^{-k}\Big(\frac{1+e^{-8kv}}{2}\Big)^{n-k}\big(1-2\E I+\E I^2\big).
\end{equation*}
Expanding the products of cosines over signs gives $\E I=D_{k,1}$ and $\E I^2=2^{-k}\sum_{\ell=0}^k\binom k\ell D_{\ell,2}$, with $D_{\ell,t}=2^{-\ell}\sum_{b=0}^\ell\binom\ell b\exp\{-2vt^2[(k-2)\ell+(2b-\ell)^2]\}$. Averaging over $k\sim\mathrm{Bin}(n,a)$ gives the exact finite-$n$ average plotted in Fig.~\ref{fig:scaling}. For the limit at fixed $k$, $n(1-I)\to2c^2\|g\|^2$ where $g_j=\sqrt n\,U_j/c$ are jointly Gaussian with covariance $B=(k-2)I_k+\mathbf 1\mathbf 1^{\top}$, and $\E\|g\|^4=(\mathrm{tr}B)^2+2\,\mathrm{tr}B^2=k^2(k^2-1)$. The boundary factor tends to $e^{-4c^2k}$. Hence $n^2\E_\theta\Delta_S^2\to4c^4k^2(k^2-1)(e^{-4c^2}/2)^k$, dominated by the summable $4c^4k^2(k^2-1)2^{-k}$, so the binomial average converges to the Poisson$(m)$ average. Writing $k^4-k^2=k^{\underline4}+6k^{\underline3}+6k^{\underline2}$ in falling factorials and using $\E[k^{\underline r}y^k]=e^{m(y-1)}(my)^r$ with $y=e^{-4c^2}/2$ gives Eq.~\eqref{eq:ens}.

\emph{S7. Numerical protocol.}
Public parameters are those released with Ref.~\cite{RecioArmengol2025}; we use the bandwidth triples of its training runs. Discrepancies are estimated as in Eq.~\eqref{eq:mmd} by sampling subsets from the kernel distribution and computing both moments exactly from Eqs.~\eqref{eq:exact} and \eqref{eq:mf} for subsets of up to 14 qubits. Larger subsets use 8192 common Monte Carlo signs, and each squared difference is corrected for its Monte Carlo variance. They occur only at the smallest training bandwidth, where they make up 1\% (D-Wave), 13\% (genomic) and 71\% (MNIST, scale-free) of the draws, and 7 to 9\% of the draws for $m=10$ in Fig.~\ref{fig:scaling}; the correction changes no reported value by more than 0.3\%. Held-out moments in Fig.~\ref{fig:orders}(b) are bias-corrected by their sampling variance. For Fig.~\ref{fig:smalln} we split the 2504 individuals of the 805-SNP data into train and test (2:1) so that no individual contributes to both; each window of 12 or 16 consecutive SNPs is trained with Adam (step $3\times10^{-3}$, $10^4$ steps, data-informed initialization, three median-heuristic bandwidths). Exact $\pq$ and $\pc$ are obtained by Walsh--Hadamard transform and by enumerating $z\in\{\pm1\}^n$, respectively. Windows of 8 and 20 SNPs, used for the divergence and win counts, are trained the same way. At $n=20$ the divergence is estimated from 4000 draws of $\pq$ with $\pc$ evaluated exactly at each draw. The per-qubit growth also holds for random circuits with $\theta_{ij}\sim\mathcal N(0,c^2/n)$: for $c=0.33$, $D(\pq\|\pc)=0.11$, $0.15$, $0.21$ and $0.29$ bits at $n=8$, 12, 16 and 20. For the comparison with trained spoofers we re-implemented the product-Bernoulli mixture of Ref.~\cite{Crognaletti2026} with its published hyperparameters ($10^4$ components; logits initialized at the circuit's one-bit marginals with Gaussian noise of variance 0.1; Adam with step 0.1; bandwidths $10.0\to7.7\to5.4$ for genomic and $9.8\to7.4\to5.4$ for MNIST; 5000 steps per bandwidth on batches of 5000 subsets drawn from pools of $10^6$ exactly computed circuit moments). On one NVIDIA RTX A6000 the fit takes 371~s (genomic) and 350~s (MNIST), of which 82 and 72~s compute the moment pools, with a peak of 7.3~GB of GPU memory. On the same draws as above, the fitted mixtures reach $\mathrm{MMD}^2$ from $7.6\times10^{-8}$ to $1.4\times10^{-6}$ (MNIST) and from $1.5\times10^{-7}$ to $7.5\times10^{-6}$ (genomic) on $\sigma=4,\dots,15$, against $9.6\times10^{-8}$ to $1.5\times10^{-6}$ and $3.0\times10^{-9}$ to $1.4\times10^{-7}$ for the sampler; Ref.~\cite{Crognaletti2026} reports $10^{-7}$ to $10^{-6}$ for its own fits. Per sample the mixture is cheaper, $O(n)$ against $O(n^2)$ operations (0.024 and 0.15~$\mu$s on the same GPU), so its fitting time is recovered only after about $3\times10^{9}$ samples. Averaged over instances at $n\ge800$, the bound of Theorem~\ref{thm:decay} lies a factor of 6 to 20 above the data of Fig.~\ref{fig:scaling} for $m=4$ and 60 to 150 for $c=0.5$, $m=10$, and Corollary~\ref{cor:mmd} has the same slope with a larger constant. For $c=0.8$, $m=10$ the limit is $1.4\times10^{-4}$; it is carried by rare subsets of two or three qubits, which 800 kernel draws do not resolve, so this setting is not shown.

For the prediction task, all five-qubit marginals on contiguous windows of the public genomic model are computed exactly from Eqs.~\eqref{eq:exact} and \eqref{eq:mf}, and the middle bit is predicted by the larger of its two conditional probabilities given the other four. For each of the 801 sites and 16 contexts we record the change in correctness and in conditional log loss when the sampler replaces the circuit; their averages over sites are maximized and minimized over all $2^{805}$ strings by dynamic programming over the last four bits. The extremes, $\pm0.87$ percentage points and $-0.0028$ to $0.0043$ bits per site, bound the change on any population with the masked site drawn uniformly. Held-out individuals are those of the public test split with neither haplotype in the public training split (280 individuals, 448560 predictions, of which 140 differ between circuit and sampler); the empirical baselines use add-one smoothing.

For the comparison at higher orders, the circuit and a pairwise Ising model $p\propto\exp(\sum_ih_iz_i+\sum_{i<j}J_{ij}z_iz_j)$ are trained on each window of Fig.~\ref{fig:smalln} with the exact objective of Eq.~\eqref{eq:mmd}, the median-heuristic bandwidths scaled by $1$, $0.5$, $0.3$ and $0.15$ (typical kernel size from $m\approx1.5$ to $n/2$), and Adam (step 0.02 with cosine decay, 6000 steps, best of two initializations from the one-bit marginals). These circuits reach training objectives within 3\% of, or below, those of the circuits of Fig.~\ref{fig:smalln}. The Ising model is also better in test total variation and test kernel discrepancy in every case. For the higher-order part, $B$ is the pairwise maximum-entropy distribution with the one- and two-point moments of $\pq$ (matched to $5\times10^{-8}$); the test log-likelihood of $(1-t)B+t\pq$ is compared with that of $B$. At $t=1$ it is lower in all 15 windows, by $0.06$, $0.13$ and $0.22$ bits on average at $n=8$, 12 and 16.

Code: \url{https://github.com/xujianscut/iqp-meanfield-sampler}. The trained parameters and data sets are those released with Ref.~\cite{RecioArmengol2025}.

\end{document}